\newif\ifjournal
\journalfalse % Use \journaltrue for REVTeX 4.2 in reprint format.
\ifjournal
\documentclass[aps,pre,reprint,amsmath,amssymb,nofootinbib]{revtex4-2}
\else
\documentclass[10pt,twocolumn,a4paper]{article}
\usepackage[top=17mm,bottom=18mm,left=17mm,right=17mm,columnsep=5.5mm]{geometry}
\usepackage{amsmath,amssymb}
\AtBeginDocument{\setlength{\abovedisplayskip}{6pt plus 2pt minus 1pt}\setlength{\belowdisplayskip}{6pt plus 2pt minus 1pt}}
\usepackage{titlesec}
\titleformat{\section}{\large\bfseries}{\thesection}{0.55em}{}
\titlespacing*{\section}{0pt}{8pt}{3pt}
\titleformat{\subsection}{\normalsize\bfseries}{\thesubsection}{0.55em}{}
\titlespacing*{\subsection}{0pt}{6pt}{3pt}
\fi
\newcommand{\T}{\mathcal T}
\newcommand{\B}{\mathcal B}
\newcommand{\F}{\mathcal F}
\newcommand{\scal}{\mathbb C I}
\newcommand{\supp}{\operatorname{supp}}
\newcommand{\sub}[1]{\par\smallskip\noindent\textit{#1}\ }
\begin{document}
\title{Is the three-dimensional Ising model integrable?}
\ifjournal
\author{Murray T. Batchelor}
\email{murray.batchelor@anu.edu.au}
\author{Yuguan Li}
\email{yuguan.li@anu.edu.au}
\affiliation{Mathematical Sciences Institute, Australian National University, Canberra ACT 2601, Australia}
\else
\author{Murray T. Batchelor and Yuguan Li\\[3pt]
\small\itshape Mathematical Sciences Institute, Australian National University, Canberra ACT 2601, Australia\\[2pt]
\small\ttfamily murray.batchelor@anu.edu.au\qquad yuguan.li@anu.edu.au}
\fi
\date{30 December 2026}
\ifjournal\else\maketitle\fi
\begin{abstract}
Recent results on the pressure of the three-dimensional Ising model raise the question of integrability. For the nearest-neighbour simple cubic model we prove that the maximum number of spins in a term of a non-scalar conserved charge grows at least logarithmically with the shorter layer period. The separations are unrestricted. If both layer periods are at least three, every conserved sum of terms involving at most three spins is scalar. We allow finite positive couplings and arbitrary finite real magnetic fields varying across the layer and repeated from layer to layer. These results restrict regular Yang--Baxter and tetrahedron constructions.

\end{abstract}
\ifjournal\maketitle\fi

\section{Introduction}
Li, Li, Qi and Sun \cite{Li} have proposed an exact solution of the nearest-neighbour Ising ferromagnet on the simple cubic lattice. They give an arithmetic construction of the pressure at all positive temperatures and arbitrary real uniform magnetic field. In a companion paper \cite{LiDiff} they obtain differential-algebraic restrictions on several zero-field thermodynamic functions. Huang \cite{Huang} has proposed a construction of the critical Ising conformal field theory.

Would an exact pressure imply integrability in the sense familiar from two dimensions?

\sub{The square lattice.}
In zero field commuting row transfer matrices share a local quantum spin Hamiltonian \cite{Onsager,Suzuki,Baxter}. In a regular Yang--Baxter construction this comes from a logarithmic derivative at a shift point. We need only one non-scalar conserved sum of terms of uniformly bounded range.

One can see this property directly. On a periodic row of at least three spins write
\[
 V_{\rm row}=\exp\Big(K\sum_j Z_jZ_{j+1}\Big)
              \exp\Big(h\sum_j X_j\Big),
\]
where $X,Y,Z$ are Pauli matrices. In these axes the current of Ref.~\cite{Prosen} is
\[
 J=\sum_j Y_j(Z_{j+1}-Z_{j-1}).
\]
It commutes with each factor separately. In commuting the bond sum through the $j$th term one obtains a factor
\[
 (Z_{j-1}+Z_{j+1})(Z_{j+1}-Z_{j-1})=0 .
\]
The transverse sum commutes with each antisymmetric pair $Y_jZ_{j+1}-Z_jY_{j+1}$. Thus $[J,V_{\rm row}]=0$ for every $K,h$. In the uniform cubic model at zero magnetic field this current is conserved on each row when the bonds between rows are removed.

\sub{The simple cubic lattice.}
Can one recover a current like $J$ by allowing arbitrarily distant pairs? Let $L\ge3$ be the shorter layer period and $w$ the maximum number of spins in a Pauli term of a non-scalar conserved operator. We prove $w\ge4$ even for the smallest layers and obtain from Eq.~(\ref{weight}) the size-dependent bound
\[
 w\ge \log_4(1+3L/2).
\]
Both bounds hold for finite positive couplings and arbitrary finite real fields, uniform or varying across a layer.

Tu \cite{Tu} excludes finite-range additive eigenoperators other than scalars for homogeneous positive couplings at zero field, allowing position-dependent coefficients. His Eq.~(4.14) maximizes the number of sites at one end of a support of maximal diagonal width. We impose no width bound. Both proofs use extreme diagonals. Following two sites on an advancing boundary relative to a one-site probe gives the diameter bound $(L-2)/4$. A separate induction gives the bound on $w$.

Chiba \cite{Chiba} treats commutators with a quantum Ising Hamiltonian, including certain strip supports. Niedzi\'o\l ka and Wojtkiewicz \cite{NW} study the signs in a bilinear Grassmann representation. We consider commuting transfers obtained from the Yang--Baxter equation or Zamolodchikov's tetrahedron equation \cite{Zam}. The solvable models of Bazhanov and Baxter \cite{BB} illustrate the importance of the precise interactions in three dimensions.

At imaginary couplings the transfer is related to kicked spin systems \cite{Osipov}. We exhibit a Yang--Baxter family acting on whole columns and discuss the complexity and independence of its extended charges \cite{CM,Lych}. The Appendix treats the body-diagonal geometry used in Ref.~\cite{Li}.

\section{The layer transfer matrix}
On the periodic square layer $\Lambda=\mathbb Z_{L_x}\times\mathbb Z_{L_y}$ let $X_i,Y_i,Z_i$ denote Pauli matrices. Write $L=\min(L_x,L_y)\ge3$. Apart from a scalar the transfer matrix is $V=BF$, where
\begin{equation}\label{V}
 \begin{aligned}
 B&=\exp\Big(\sum_{\langle ij\rangle}K_{ij}Z_iZ_j+\sum_i H_i Z_i\Big),\\
 F&=\exp\Big(\sum_i h_iX_i\Big).
 \end{aligned}
\end{equation}
Indeed the ratio of the unequal to equal spin weights across a vertical bond is $\exp(-2K_{z,i})=\tanh h_i$. Thus $h_i$ describes a vertical interaction, whereas $H_i$ is the reduced magnetic field. Both couplings and fields may vary across a layer and are repeated from layer to layer. We need only
\begin{equation}\label{nz}
 \sinh(2K_{ij})\ne0,\qquad \sinh(2h_i)\ne0
\end{equation}
on each edge and site. These conditions include all finite strictly positive couplings and also allow complex values. No estimate deteriorating near the critical point enters the argument.

In the homogeneous zero-field case the symmetric transfer used by Tu \cite{Tu} is $B^{1/2}FB^{1/2}=B^{-1/2}VB^{1/2}$. Conjugation by either half bond layer $B^{\pm1/2}$ enlarges a support by at most one lattice step. Thus the two conventions are equivalent for the exclusion of uniformly bounded range. Tu uses the span of a lifted box. We use periodic distance.

Expand $Q$ uniquely in tensor products of $I,X,Y,Z$. A term means a string with nonzero coefficient. Its support is the set of nonidentity factors, its weight the cardinality of this set and its diameter the maximum periodic sup distance between its sites. We assign diameter zero to the identity. The support of $Q$ itself is the union over all terms. Write $\mathcal S_R$ for the span of strings of diameter at most the nonnegative integer $R$. In particular a sum of on-site terms belongs to $\mathcal S_0$ even if its support is the whole plane.

Let $\B,\F$ denote conjugation by $B,F$ respectively and put
\begin{equation}
 \T=\B\F,\qquad Q_j=\T^j Q=V^j Q V^{-j}.
\end{equation}
The assertion we shall prove is slightly stronger than conservation requires. With $t=R+1$,
\begin{equation}\label{main}
 L>4R+2,\qquad Q_0,Q_t,Q_{-t}\in\mathcal S_R
 \quad\Longrightarrow\quad Q\in\scal .
\end{equation}
There is no restriction on the intermediate operators. In particular the conclusion holds for an eigenoperator $\T Q=\lambda Q$ in $\mathcal S_R$. For a nonzero eigenoperator $\lambda\ne0$ by invertibility.

\section{Two sites on the advancing boundary}\label{front}
We call conjugation by $F^{\pm1}$ a transverse step and by $B^{\pm1}$ a bond step. The on-site factors in $B$ commute with all bonds and cannot enlarge a support. A transverse step preserves each exact support subspace, since it fixes the identity and acts invertibly on traceless matrices at each site. A bond step enlarges a support by at most one nearest-neighbour step. Only bonds incident on the initial support need be applied, as all bond factors commute. Both observations hold also for inverse steps.

Work first in a planar patch. Put $d=x+y$ and suppose that just before a bond step the outermost occupied diagonal is $d=D$. Suppose there is an off-diagonal component in the $Z$ basis at some site on this diagonal. We show how to continue it through successive bond steps separated by transverse steps.

\sub{The first step.}
Fix the set $M$ of flipped spins in a matrix element and their row values $\sigma_u=\pm1$. In this sector the matrix element is a function $g$ of the other spins $z_v$. Taking the ratio of diagonal weights, $\B^\epsilon$ with $\epsilon=\pm1$ multiplies $g$ by
\begin{equation}\label{mult}
 \exp\Big(2\epsilon\sum_{u\in M}H_u\sigma_u\Big)
 \prod_{v\notin M}\exp\Big(2\epsilon z_v
             \sum_{u\sim v,\ u\in M} K_{uv}\sigma_u\Big).
\end{equation}
All dependence on the magnetic field is in the first factor. For fixed $M$ and $\sigma$ it is independent of every unflipped spin and nonzero for either time direction, even for finite complex $H_u$. A bond with both ends flipped contributes nothing to the difference. Sectors with different $M$ or $\sigma$ cannot mix in this step.

\begin{figure}[htb]
\centering
\setlength{\unitlength}{0.94pt}
\begin{picture}(252,93)
\put(28,12){\line(1,0){128}}
\put(12,60){\line(1,0){160}}
\multiput(28,12)(32,0){5}{\line(-1,3){16}}
\multiput(28,12)(32,0){5}{\line(1,3){16}}
\multiput(28,12)(32,0){5}{\circle*{5}}
\multiput(12,60)(32,0){6}{\circle{5}}
\put(12,60){\circle{10}}\put(172,60){\circle{10}}
\put(12,70){\makebox(0,0)[b]{$p$}}\put(172,70){\makebox(0,0)[b]{$q$}}
\put(28,7){\makebox(0,0)[t]{$a$}}\put(156,7){\makebox(0,0)[t]{$b$}}
\put(190,12){\makebox(0,0)[l]{$d=D$}}
\put(190,60){\makebox(0,0)[l]{$d=D+1$}}
\end{picture}
\caption{A bond step. Filled circles denote flips in one sector and sloping lines denote bonds. Each outer site on the next diagonal has one flipped neighbour.}
\label{tips}
\end{figure}
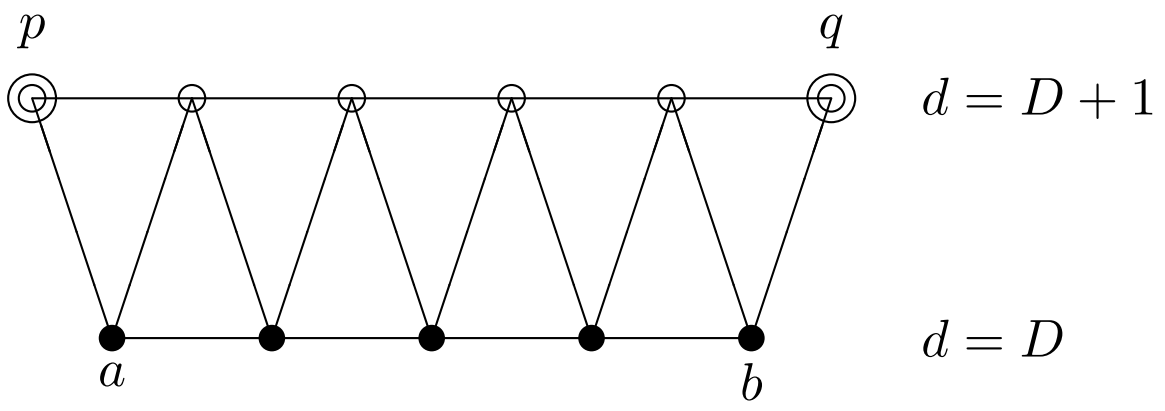

Choose a nonzero sector with flips on $D$ and let $l,r$ be their least and greatest horizontal coordinates. The new sites
\begin{equation}
 p=(l,D-l+1),\qquad q=(r+1,D-r)
\end{equation}
on $D+1$ each have just one flipped neighbour, say $a,b$ respectively. The neighbours may coincide. Figure~\ref{tips} shows the case of five consecutive flips. The function $g$ is independent of $z_p,z_q$. Taking the coefficient of $z_pz_q$ by averaging over these two spins alone gives
\begin{equation}
 \sinh(2\epsilon K_{ap}\sigma_a)\sinh(2\epsilon K_{bq}\sigma_b)
 \, M_{\rm rest}\,g ,
\end{equation}
where $M_{\rm rest}$ includes the magnetic factor and all remaining bonds in (\ref{mult}). This is nonzero by (\ref{nz}) and pointwise invertibility of $M_{\rm rest}$. We leave the spins between the two sites free. There may be cancellation at a site with two flipped neighbours.

\sub{Continuation.}
Immediately after the bond step the only factors possible at $p,q$ are $I,Z$. Write $A_{ZZ}$ for the coefficient of $Z_pZ_q$ with all other sites left as operators. Its matrix element in the chosen sector is the nonzero function just obtained. Other sectors correspond to different matrix units on the remaining sites and cannot cancel it. Let $P$ project a one-site matrix onto its off-diagonal part. After the next transverse step the joint off-diagonal projection at $p,q$ is
\begin{equation}
 (P\F_p^\epsilon Z_p)\otimes(P\F_q^\epsilon Z_q)
       \otimes\F_{\rm rest}^\epsilon A_{ZZ}\ne0.
\end{equation}
Indeed $P\F_i^\epsilon Z_i=-{\rm i}\epsilon\sinh(2h_i)Y_i$, and each of the three other input components has an identity at one of the selected sites. It is the joint projection that allows us to choose a single sector containing both flips. Its extreme flips may be still further apart.

After $t$ bond steps at least one string contains two sites on $D+t$ separated horizontally by at least $t$. A final transverse step preserves this statement. The proof also works with operator-valued coefficients on a separate set of spins undergoing an independent invertible evolution. This last observation will be used in Section~\ref{body}.

\section{The range of a conserved quantity}\label{diam}
Suppose a term of $Q$ touches $s$, taken as origin, and put $C=[Q,O_s]$ for a one-site probe. We use the identity
\begin{equation}\label{probe}
 \T^j C=[Q_j,\T^j O_s].
\end{equation}
Only terms touching $s$ contribute to $C$. If the probe is a Pauli matrix, multiplication by it is injective on the strings anticommuting with it. Thus we may retain any selected term touching $s$ by a suitable choice of probe.

Suppose first that a term touching $s$ reaches a second site. Relabel the sites and their couplings by reflecting the axes as necessary so that the largest $d$ reached by terms touching $s$ is $D>0$. Choose the probe to retain a term at that extremity. At a selected site there the diagonal subspace and its inverse image under $\F$ intersect in $\scal$ by (\ref{nz}). This remains true with arbitrary coefficients at the other sites. Consequently either $C$ or $\F C$ has an off-diagonal component there. In the first case evolve backwards, beginning with $\B^{-1}$, and in the second forwards, beginning with $\F$. After $t=R+1$ bond steps the two sites found in Section~\ref{front} are outside the probe diamond $|x|+|y|\le t$.

If all terms touching $s$ are on-site, use $O_s=\F^{-1}Z_s$ forwards or $O_s=Z_s$ backwards. Their common one-site commutant is scalar, so at least one choice gives a nonzero commutator. Just before the first bond step it is a commutator with $Z_s$ and hence off-diagonal. The probe itself is then $Z_s$ and loses its first step of growth. The two sites reach $d=t$ while the probe remains within distance $t-1$ in the nearest-neighbour metric.

In either case select a string on the left of (\ref{probe}) with a nonzero coefficient and both exterior sites occupied. The probe on the right acts as the identity at both sites. Every product contributing to that coefficient must therefore supply both sites from one term of $Q_j$, where $j=t$ or $-t$.

The probe diamond uses nearest-neighbour distance. For the diameter of a term we must check the periodic sup distance. The lifted calculation lies in $[-R-t,R+t]^2$ and $L>2(R+t)$. Even if the two final boundaries are adjacent across a seam, neither was reached before the last bond step. A path attaining $D+t$ never decreases its horizontal coordinate, so the separation $\delta$ satisfies
\begin{equation}
 R+1\le\delta\le 2R+t=3R+1,\qquad L_x-\delta>R .
\end{equation}
Both sites are therefore more than $R$ apart on the torus. This proves (\ref{main}). In a chain there is only one advancing site in the chosen direction. The contradiction requires two.

\section{A bounded number of spins at arbitrary separations}\label{body}
For example, a sum $\sum_{i,j}c_{ij}X_i Z_j$ may contain pairs separated by half the layer period. Equation~(\ref{main}) alone does not exclude such a sum. To treat this possibility we allow a set $A$ on which there is no restriction at all. Denote its closed periodic sup neighbourhood of radius $a$ by $N_a(A)$, with $N_a(\varnothing)=\varnothing$ and $\operatorname{dist}(s,\varnothing)=\infty$.

Set $H_0=r_0=0$. At step $w\ge1$ write $R=r_{w-1}$, $h=H_{w-1}$ and $t=R+1$. Set
\begin{equation}\label{rec}
 H_w=h+t,\qquad r_w=2(R+t)=4R+2 .
\end{equation}
In particular $2H_w\le r_w$ by induction, since $r_w-2H_w=2(R-h)$ and $2h\le R$. We claim that for $L>4R+2$ the following implication holds. If for every $|j|\le H_w$ each term of $Q_j$ has at most $w$ sites outside $N_{|j|}(A)$, then
\begin{equation}\label{ind}
 \supp Q\subseteq N_{r_w}(A).
\end{equation}
For $w=0$ this follows at time zero without any size condition. For $w\ge1$ assume the result at $w-1$.

\sub{Removing one spin.}
Fix $|j|\le t$ and a site $b$ with $\operatorname{dist}(b,A)>t+2h$. At further time $|k|\le h$ the commutator $[Q_j,O_b]$ becomes
\begin{equation}
 [Q_{j+k},\T^k O_b].
\end{equation}
Put $A'=N_{|j|}(A)\cup\{b\}$. Since $|j+k|\le H_w$ and $\operatorname{dist}(b,A)>t+2h$, we have
\[
 N_{|j+k|}(A)\subseteq N_{|k|}(A'),\qquad
 N_{|k|}(b)\cap N_{|j|+|k|}(A)=\varnothing .
\]
Each term of $Q_{j+k}$ contributing to the commutator must meet the probe region $N_{|k|}(b)$. At least one of its at most $w$ exterior sites thus lies inside $N_{|k|}(A')$. Even if this factor cancels on multiplication, every new factor is in the probe region. At most $w-1$ sites remain outside $N_{|k|}(A')$. The induction hypothesis now applies to $[Q_j,O_b]$ throughout the required interval $|k|\le h$, since the size bound at the preceding step is weaker. Varying the Pauli probe at $b$ shows that every term of $Q_j$ touching $b$ lies in
\begin{equation}\label{two}
 N_R(b)\ \cup\ N_{R+|j|}(A).
\end{equation}
Here we have used the injectivity on anticommuting strings noted after (\ref{probe}).

\sub{Separating the two regions.}
Suppose now that $s$ in the support of $Q$ is farther than $r_w$ from $A$. By (\ref{two}) at $j=0$ the commutator at $s$ is supported in $N_R(s)\cup N_R(A)$. Just before bond step $j$, $1\le j\le t$, each region has radius at most $R+j-1$ about its initial set of centres. Their separation is at least $r_w+1-2(R+j-1)=2(t-j)+3$. Thus even their one-step enlargements are disjoint. To see the consequence for a general commutator, expand it as $\sum_\alpha C_\alpha\otimes D_\alpha$ on these two regions with the $D_\alpha$ linearly independent. The bond and transverse steps act separately on the two factors. The second evolution is injective, so the images of the $D_\alpha$ remain independent. A nonzero contribution detected in one $C_\alpha$ cannot disappear by cancellation with the others.

Apply Section~\ref{diam} at $s$, treating the second region as operator coefficients. The on-site case there applies also when the only local factor is at $s$ and the other factors are in the distant region. The two exterior sites are separated by more than $R$. Each such site $b$ satisfies
\begin{equation}
 \operatorname{dist}(b,A)>r_w-(R+t)=R+t\ge t+2h .
\end{equation}
At time $j=\pm t$ apply (\ref{two}) to one of them. The other lies outside $N_R(b)$ by separation and outside $N_{R+t}(A)$ by the distance estimate. This contradicts (\ref{probe}) and proves (\ref{ind}).

Take $A=\varnothing$ and let $Q$ be a non-scalar eigenoperator whose greatest term weight is $w$. Then (\ref{ind}) would make $Q$ scalar if $L>4r_{w-1}+2$. Thus $L\le r_w$. Solving (\ref{rec}) gives
\begin{equation}\label{weight}
 L\le \frac{2(4^w-1)}{3},\qquad w\ge\log_4(1+3L/2).
\end{equation}
The terms attaining the largest weight and diameter need not coincide.

\sub{Three spins at any separation.}
For positive in-plane couplings every eigenoperator of weight at most three is scalar for $L\ge3$. Assume (\ref{nz}) and put $Q'=\F Q=\lambda\B^{-1}Q$, with $\lambda\ne0$. Since $\F$ preserves exact supports, $Q'$ also has weight at most three. Fix $M,\sigma$ as in (\ref{mult}). The matrix elements of $Q,Q'$ have degree at most $3-|M|$ in the unflipped signs.

Write $N(a)$ for the four neighbours of $a$. For $a\ne c$ at most two of them lie in $N(c)\cup\{c\}$. Indeed adjacent sites have at most one common neighbour, possible only along a period of three. Nonadjacent sites have at most two, by counting two-step paths along one axis or using both axes.

For three flips choose $a,b$ with equal row signs and denote the third by $c$. Some $v\in N(a)$ lies outside $N(c)\cup\{b,c\}$. Its flipped neighbours are $a$ alone or $a,b$. By positivity the multiplier in (\ref{mult}) with $\epsilon=-1$ varies with $z_v$. Both matrix elements must be constant and hence vanish.

For each of two flipped sites choose two unflipped neighbours adjacent to that site alone among the flips. Fix the remaining signs. On these four sites both functions are affine and, up to a nonzero scalar, have the form $g$ and $g\prod_i f_i$, with $f_i=\exp(-2K_{ui}\sigma_u z_i)$ for the unique flipped neighbour $u$ of $i$. In the product basis formed from $\{1,f_i\}$ an affine function contains at most one $f_i$ per term. Since $f_i^2=2\cosh(2K_{ui})f_i-1$, multiplication by $\prod_i f_i$ leaves at least three factors per term. Thus $g=0$.

The matrix units with flip set $M$ span the same space as the Pauli strings with $X,Y$ on $M$ and $I,Z$ elsewhere. Thus both operators now have at most one flip per string. Put $\widetilde Z_i=\F_i Z_i$. By (\ref{nz}), $Z_i,\widetilde Z_i,X_i$ form a basis of traceless matrices. On any three-site support every Pauli term of $Q'$ contains at least two $Z$ factors, retained on expansion in this basis. But $Q'=\F Q$ also requires at least two $\widetilde Z$ factors, since each three-site term of $Q$ contains at least two $Z$ factors. No basis product on three sites meets both requirements.

The weight is therefore at most two. For one flip both functions are now affine and the same four-factor argument on its neighbours applies. Thus $Q$ is diagonal and $\F Q=\lambda Q$. Each nonempty product of $Z$ matrices produces a nonzero coefficient of the corresponding product of $Y$ matrices by (\ref{nz}). No other support contributes, so $Q$ is scalar.

The two-spin conclusion needs only (\ref{nz}), since two flips then give constant functions and one neighbour adjacent to just one flip suffices. Only the three-flip step used positivity.

On the $3\times3$ torus at $K_{ij}={\rm i}\pi/4$, $H_i=0$, choose one site in each row and column to form $S$. Each of the six products $X_S=\prod_{i\in S}X_i$ commutes with $F$ and with $B$. Indeed $X_S B X_S B^{-1}=\prod_{\langle ij\rangle\in\partial S}(-{\rm i}Z_iZ_j)=I$, since the cut has twelve bonds and even degree at every site.

\section{What regularity would imply}\label{regular}
Suppose a differentiable family $W(u)$ commutes with $V$ and is invertible at $u_0$. This includes a commuting family with $W(u_*)=cV$, $c\ne0$. The Ising point $u_*$ need not be the regular point $u_0$. Consider
\begin{equation}\label{der}
 D=W(u_0)^{-1}W'(u_0),\qquad [D,V]=0 .
\end{equation}
In a homogeneous periodic Yang--Baxter row with $R(0)=P$, the interchange of the two spin spaces, the undifferentiated row is a shift. Undoing it leaves one insertion of $P R'(0)$ on successive spins, summed over its positions \cite{Baxter}. If those spins are individual spins of the layer, even an ordering that takes successive spins far apart cannot evade (\ref{weight}).

\sub{A tetrahedron construction.}
In vertex notation one writes the tetrahedron equation, with parameters suppressed, as \cite{Zam}
\begin{equation}\label{te}
 R_{123}R_{145}R_{246}R_{356}
 =R_{356}R_{246}R_{145}R_{123}.
\end{equation}
The subscripts specify tensor factors. Kuniba \cite{Kuniba} discusses both the form (\ref{te}) and the version with a three-dimensional $R$ operator intertwining three $L$ operators. With suitable intertwiners, parameters and boundary traces one can use local exchanges to commute two layers \cite{BS}. Talalaev \cite{Tal} constructed a weight matrix for the three-dimensional Ising model satisfying a twisted tetrahedron equation. A relation between weights alone does not supply the commuting family considered here. We assume commutation with $V$. The regularity condition below is a separate hypothesis on the layer weights.

Take a fixed network of directed lines with one input and one output per physical spin and ordinary internal contractions. Suppose each vertex is differentiable and at $u_0$ is a nonzero scalar times a permutation of at most $p$ individual two-state factors, including auxiliary factors. The permutation routes whole factors independently of their values. A permutation of spin configurations need not qualify. The open paths permute the physical spins and every closed path contributes a factor two.

Mark the vertices changed in a term of the expansion. Every path missing the marks retains its original delta function. On multiplying on the left by $W(u_0)^{-1}$ this gives the identity on each corresponding spin. Repeated visits to a marked vertex count only once per path. Closed paths contribute no further external spins. Thus changing $s$ vertices affects at most $ps$ spins.

For the first derivative $s=1$. The sum of the insertions commutes with $V$ and is scalar for $L>2(4^p-1)/3$ by (\ref{weight}). For positive in-plane couplings and $p\le3$ it is scalar for every $L\ge3$. For analytic weights let $k$ be the first non-scalar order in $W(u_0)^{-1}W(u_0+z)$, if any. Since $s\le k$ and each coefficient commutes with $V$, for positive in-plane couplings we have
\begin{equation}\label{order}
 pk\ge\max\{4,\lceil\log_4(1+3L/2)\rceil\}.
\end{equation}
Under (\ref{nz}) alone the logarithmic bound still holds.

\sub{When the gauge freedom suffices.}
For two homogeneous periodic constructions we can do more at fixed size. The first is a single row through all individual spins in any cyclic order, with a two-state auxiliary space and the regular swap above. The second is a square layer with a physical spin $q$ and horizontal and vertical auxiliary spins $a,b$ at each vertex. Let the regular vertex route
\[
 (q,a,b)\longmapsto(b,q,a)
\]
with auxiliary lines directed along $e_1,e_2$. This is a hypothesis on the physical layer alone. Indeed substituting that cycle in all four positions of (\ref{te}) sends the list of factor labels $(1,2,3,4,5,6)$ to $(6,3,5,1,2,4)$ on the left and $(5,6,3,1,2,4)$ on the right.

Take the same analytic vertex at each site and set $z=u-u_0$. After normalisation let its expansion at a given stage be
\[
 P\big[I+z^d h+O(z^{d+1})\big],\qquad d\ge1,
\]
where $P$ is the corresponding routing. The undisturbed transfer is a shift, by $e_1+e_2$ in the layer. The coefficient at order $d$ after removing the shift is the sum of copies of $h$ on successive pairs in the row, or on
\[
 (i,i-e_1,i-e_1-e_2)
\]
in the layer. Indeed the horizontal input comes from the preceding physical site and the vertical input from the preceding horizontal line. In both cases the sum is scalar for every $L\ge3$ by Section~\ref{body}. This remains true under (\ref{nz}) alone. The only possible three-flip sets are the triangles just described. For the displayed triangle $i+e_2$ is adjacent to $i$ alone among its three sites. Thus the multiplier in (\ref{mult}) is nonconstant without any sign condition on the couplings.

Each pair of sites in a translated triangle belongs to just one such triangle, as its three edge directions are distinct up to sign. The corresponding uniqueness holds for the row edges. Consequently no Pauli term occupying two or more sites can cancel. After subtracting a scalar, $h$ consists of one-site matrices whose sum is zero.

Conjugate the vertex on its auxiliary factors by $\exp(z^d A)$ in the row or $\exp(z^d A)\otimes\exp(z^d B)$ in the layer. These changes cancel on internal lines. Pulling them through $P$ adds respectively
\[
 (A,-A),\qquad (A,B-A,-B)
\]
to the ordered list of traceless one-site matrices. For example, a triple $(D_1,D_2,D_3)$ of sum zero is removed by $A=-D_1$, $B=D_3$. The remaining scalar $cI$ in $h$ is removed by multiplying the vertex by $1-cz^d$. Thus the transfer changes by a scalar factor only and the first possible correction now has order $d+1$. Iteration to each finite order shows that the original transfer has all Taylor coefficients proportional to the shift. The identity theorem extends this conclusion to the connected analytic domain containing the regular point. The Ising point must lie in this domain for the exclusion to apply. Convergence of the gauges is unnecessary. Neither construction can then contain the strictly positive Ising transfer, which has no zero entries. For general routings, closed auxiliary loops or repeated pairs can invalidate this argument.

\sub{A family with bounded propagation.}

Let $W(u)$ be a differentiable family of invertible matrices commuting with $V$ on an interval. Suppose that $W(u)O_sW(u)^{-1}$ is supported in $N_\rho(s)$ for every one-site operator $O_s$, with $\rho$ uniform in $u$. For $L>8\rho+2$ we find
\begin{equation}\label{rigid}
 W(u)=c(u) W(u_0).
\end{equation}
First observe that the inverse has the same propagation bound. For an operator $O_A$ supported on $A$ and $s\notin N_\rho(A)$,
\[
 [W^{-1}O_AW,O_s]=W^{-1}[O_A,WO_sW^{-1}]W=0 .
\]
An operator commuting with the full matrix algebra at every outside site acts as the identity there, so $W^{-1}O_AW$ is supported in $N_\rho(A)$.

Now write $D=W^{-1}W'$ at each $u$. It commutes with $V$ and
\begin{equation}
 [D,O_s]=W^{-1}\frac{d}{du}\big(WO_sW^{-1}\big)W .
\end{equation}
Differentiation preserves the fixed support bound and the outer conjugation gives support in $N_{2\rho}(s)$. Applying the Pauli probe test at every occupied site of each term gives $D\in\mathcal S_{2\rho}$. Equation (\ref{main}) makes $D$ scalar. Locally we may divide $W$ by any one of its nonzero entries. The derivative of the resulting matrix vanishes, giving (\ref{rigid}) throughout the interval. Mutual commutativity of the $W(u)$ was not required.

For the homogeneous zero-field model Tu proves in Secs.~5.2 and 5.3 of Ref.~\cite{Tu} finiteness modulo scalars for invertible circuits of prescribed depth and range, and isolation up to scalars of the physical transfer for local scalar weights on two layers. Equation~(\ref{rigid}) assumes differentiability and bounds the propagation of observables directly. It requires no circuit decomposition and allows the magnetic fields of (\ref{V}).

In particular varying the bond weights in (\ref{V}) gives a transfer of propagation radius one. For $L>10$ every differentiable path of such transfers commuting with $V$ is constant up to normalisation. An auxiliary trace need not preserve bounded propagation.

\section{Extended column charges}

Throughout this section we set $H_i=0$. The global spin reversal $\prod_i X_i$ commutes with $V$ and satisfies both lower bounds. Another useful illustration occurs for $K_{ij}=h_i={\rm i}\pi/4$ on a periodic square of side $n$ divisible by four. Put $\mathcal Y_j=\prod_k Y_{j,k}$ and $\mathcal Z_j=\prod_k Z_{j,k}$. Direct conjugation in (\ref{V}) gives
\begin{equation}\label{column}
 \T\mathcal Y_j=\mathcal Z_j,\qquad
 \T\mathcal Z_j=\mathcal Z_{j-1}\mathcal Y_j\mathcal Z_{j+1}.
\end{equation}
Indeed $F$ rotates $Y$ to $-Z$ and $Z$ to $Y$. The vertical bonds commute with the column products and the two horizontal bonds at a site together give a minus sign and the two neighbouring $Z$ factors. The signs cancel in the column products. Hence $\T$ translates $\mathcal Y_j\mathcal Z_{j+1}$ by one column. Their sum is conserved. Each term has weight $2n$ and diameter $n/2$. The same local obstruction holds here as at positive temperature, yet there are simple conserved quantities extending across the layer.

The other choice $h_i=-{\rm i}\pi/4$, corresponding to $K_{z,i}={\rm i}\pi/4$, gives the same action on these columns. Indeed changing the sign of $h_i$ at every site multiplies $F$ by the global spin reversal up to a scalar, and each column product commutes with that reversal.

\subsection{Counting terms and counting spins}
Put $G_j=\mathcal Y_j\mathcal Z_{j+1}$. These are commuting involutions since $n$ is even. Every nonempty product of distinct $G_j$ is traceless. At a selected column $j$ it contains either $\mathcal Y_j$ or $\mathcal Y_j\mathcal Z_j$. Thus for every choice of signs $g_j=\pm1$ the joint projector has trace
\begin{equation}
 \operatorname{tr}\left[2^{-n}\prod_{j=0}^{n-1}(I+g_jG_j)\right]=2^{n^2-n}.
\end{equation}
In particular all sign configurations occur.

Since $\T$ translates the $G_j$, the operators
\begin{equation}\label{pairs}
 A_r=\sum_{j=0}^{n-1}G_jG_{j+r},\qquad 1\le r\le m<n/2
\end{equation}
commute with $V$ and with one another. Each sum contains exactly $n$ distinct Pauli strings up to phase. Indeed distinct subsets of generators give distinct strings up to phase by the trace argument, and $r<n/2$ prevents double counting of an unordered pair. A string acts on $3n$ spins for $r=1$ and $4n$ otherwise. Thus on $N=n^2$ spins each charge has only $\sqrt N$ terms, although every term extends across the layer.

\subsection{A Yang--Baxter equation on columns}
The distinction between a spin and a column can be seen directly. On two columns put $Y_c=Y^{\otimes n}$, $Z_c=Z^{\otimes n}$ and
\begin{equation}
 \check R(u)=\exp(uY_c\otimes Z_c),\qquad
 R(u)=P\check R(u).
\end{equation}
Here $P$ interchanges entire columns. Since $Y_c$ commutes with $Z_c$, the two generators on three successive columns commute. Addition of the exponents gives the braided Yang--Baxter equation
\[
\begin{aligned}
 &\check R_{12}(u)\check R_{23}(u+v)\check R_{12}(v)\\
 &\quad=\check R_{23}(v)\check R_{12}(u+v)\check R_{23}(u).
\end{aligned}
\]
Take the trace over an auxiliary column $a$,
\[
 \tau(u)=\operatorname{tr}_a R_{a,n-1}(u)\cdots R_{a,0}(u).
\]
In a joint eigenbasis of $Y_c,Z_c$ the interchange at site $j$ passes the state of column $j$ to the next site. The trace closes the last link. Removing the shift gives
\begin{equation}
 \tau(0)^{-1}\tau(u)=\exp\Big(u\sum_j G_j\Big).
\end{equation}
The shift leaves $\sum_j G_j$ invariant. Thus $[\tau(u),\tau(v)]=[\tau(u),V]=0$ at the uniform coupling of (\ref{column}). The logarithmic derivative gives $\sum_j G_j$. The separate pair sums (\ref{pairs}) are conserved by cyclic translation of the $G_j$. Their degree bound below uses the full set of sign configurations. This abelian construction gives a symmetry at fixed coupling. Its permutation exchanges two spaces of dimension $2^n$ and each term in the charge acts on $2n$ spins.

\subsection{The least degree of a polynomial relation}
At finite size even one matrix satisfies a polynomial equation. Let $\delta_m(n)$ be the least total degree of a nonzero polynomial over $\mathbb C$ which vanishes on $A_1,\ldots,A_m$. The coefficients may be chosen afresh at each size. For $4\mid n$ and $1\le m<n/2$ we find
\begin{equation}\label{degree}
 1+\left\lfloor\frac{n}{2m}\right\rfloor\le\delta_m(n)\le
 \begin{cases}
 n/2+1,&m=1,\\
 n/2,&m\ge2 .
 \end{cases}
\end{equation}
In particular $\delta_1(n)=n/2+1$. For every fixed $m$ the least degree grows linearly with the side of the layer.

\sub{Lower bound.}
In a joint eigenspace the eigenvalues are the cyclic correlations
\begin{equation}
 A_r(g)=\sum_j g_jg_{j+r}.
\end{equation}
The products $\chi_S(g)=\prod_{j\in S}g_j$, for subsets $S$ of the circle, are linearly independent since they are orthogonal under uniform averaging over the signs. We use one such product to distinguish any chosen monomial of highest degree in a proposed relation.

Suppose that degree is $k\ge1$ with $2mk\le n$. Write the chosen monomial as $A_{r_1}\cdots A_{r_k}$, allowing repetitions. In $k$ consecutive disjoint blocks of length $2m$ on the circle mark the sites at offsets $0$ and $r_i$ in block $i$, starting the count at zero. Take $S$ to be the set of these $2k$ sites.

A factor $A_r$ contributes an edge of length $r$. Since $g_j^2=1$, a product of at most $k$ edges can give $\chi_S$ only if it uses exactly $k$ edges, each marked site occurring once. For $k=1$ the pair determines its lag. For $k\ge2$ the gaps between marks alternate between $r_i$ and $2m-r_i$, with the unused length added to the last gap. Two consecutive gaps sum to more than $m$. An allowed edge can therefore join only consecutive marks in circular order.

There are just two ways to pair consecutive marks around the circle. One pairs the marks within each block. The other uses all the gaps between blocks. Each such gap is at least $m$, so the second pairing is possible only when all $r_i=m$ and there is no unused length. It then gives the same monomial. The coefficient of $\chi_S$ in the chosen monomial is a positive integer and in every other monomial of degree at most $k$ it is zero. Thus no cancellation is possible, proving the lower bound.

\sub{Upper bound.}
The number of changes of sign around the circle is even and can take every even value from zero to $n$. Hence $A_1$ has precisely the $n/2+1$ eigenvalues $n-4j$, $0\le j\le n/2$. At the two extremes the signs are constant or alternating. In both cases $A_2=n$ on the corresponding eigenspace. Thus for $m\ge2$,
\begin{equation}\label{relation}
 (A_2-nI)\prod_{j=1}^{n/2-1}\big[A_1-(n-4j)I\big]=0 .
\end{equation}
This gives the second upper bound in (\ref{degree}).

\sub{Independence.}
Lychkovskiy \cite{Lych} distinguishes identities which follow from the separate spectra from those which restrict the joint spectrum. Equation (\ref{relation}) is of the latter kind. The constant configuration gives $A_1=n$, while repeating $++--$ gives $A_2=-n$. These two individually allowed values cannot occur together. Substitution of the pair $(n,-n)$ in the polynomial in (\ref{relation}) gives a nonzero value.

Fix $m$ and a degree $D$. By (\ref{degree}), for all sufficiently large $n$ no nonzero polynomial of degree at most $D$ vanishes on the first $m$ charges, even if its coefficients depend on $n$. In particular the sequences of charges are algebraically independent over $\mathbb C$ when sequences agreeing at all sufficiently large sizes are identified. For $m\ge2$, (\ref{relation}) still imposes a joint constraint at each admissible finite size. Its degree grows with $n$, yet it contains only $O(n)$ monomials in the charges when expanded. Counting these monomials is different from counting Pauli strings after multiplication. The degree estimate alone does not establish strong functional independence in the sense of Ref.~\cite{Lych} or place the transfer matrix in any of the Hamiltonian classes of Ref.~\cite{CM}.

\section{Concluding remarks}
The nearest-neighbour cubic Ising model with finite positive couplings is not integrable in the local transfer-matrix sense of the zero-field square lattice. Tu \cite{Tu} excluded bounded range at zero field for homogeneous couplings. Even allowing arbitrary separations, Eq.~(\ref{weight}) excludes bounded spin count. Our bounds on diameter and weight both hold for arbitrary finite real fields repeated from layer to layer.

This covers every finite uniform field in the proposed solution of Li, Li, Qi and Sun \cite{Li}, including zero field at the critical temperature. An exact pressure would leave the obstruction intact. Our argument provides no test of their pressure formula. Likewise a conservation law in a critical continuum theory \cite{Huang} need not give a local conserved quantity at finite lattice spacing.

For positive couplings, let a transfer family with differentiable vertex weights commute with $V$ near a regular point. If each vertex there routes at most three individual two-state factors by a permutation, up to a nonzero scalar, the logarithmic derivative is scalar for every $L\ge3$. The stronger analytic exclusions require the two specified routings. Singular points and other representations remain possible. The column example gives an extended symmetry at one imaginary coupling. Can local weights satisfying the tetrahedron equation generate a commuting family containing the physical cubic transfer with only extended charges?

\section*{Acknowledgements}
This work was supported by the Australian Research Council through grant DP240100838.

\sub{Use of AI.}
We used ChatGPT to help develop and check the mathematical arguments, write verification scripts and prepare the manuscript.

\appendix
\small
\section{Transfer along a body diagonal}\label{diag}
The body-diagonal geometry in Sec.~6.2 of Ref.~\cite{Li} gives a different problem. On an $L\times L$ torus take $s_i,t_i=\pm1$ and write $D=\{0,e_1,e_2\}$ and
\begin{equation}
 T(s,t)=r(s)c(t)\exp\Big(K\sum_i\sum_{d\in D}t_i s_{i+d}\Big).
\end{equation}
Allow arbitrary nonvanishing row and column factors, including those from a finite real magnetic field. For $0<K<\infty$ and $L\ge15$ we obtain
\begin{equation}
 \begin{aligned}[b] & [Q,T]=0,\quad Q_{s,s'}=0\ \hbox{if }d_H(s,s')>2\\
 &\hspace{30mm}\Longrightarrow\quad Q\in\scal ,\end{aligned}
\end{equation}
where $d_H$ counts differing spins. The allowed entries may depend on every unflipped spin. The proof is independent of the preceding sections and uses a finite rank calculation. In particular we need no inverse of $T$. When $3$ divides $L$, configurations with plus spins on just one colour of $i_1-i_2\bmod 3$ give proportional rows for the three choices of colour.

\subsection{A restriction to one fixed spin}
Set $u=\tanh(2K)$ and $q=u^2$. For a triangle $U$ and $\sigma=\pm1$ put
\[
 R_{U,\sigma}(x)=\prod_{v\in U}(1-\sigma u x_v).
\]
The ratio of the entry after flipping $s_j$ to the original entry is $R_{j-D,s_j}(t)$ times a nonzero factor depending only on $s$. Two flips give the product, with the common site, if present, included twice. Column flips use $i+D$. This is the reason for working with both triangle orientations.

Take all triangles $U=i+D$ and form the family $\mathcal W$ consisting of 1, all $R_{U,\sigma}$ and all $R_{U,\sigma}R_{V,\tau}$ for unordered distinct centres and independently chosen signs. Use $\mathcal W^-$ for the reflected family. The key property proved in the following two subsections is that each family remains linearly independent on fixing \emph{any one spin} to either value.

Divide $QT=TQ$ entry by entry by $T$. As a function of $t$, the left side expands in $\mathcal W^-$. The coefficient belonging to a flip set $F$ and signs $\sigma$ is
\[
 {\bf1}_{s|_F=\sigma}\ Q_{s,s^F}\,
 \frac{r(s^F)}{r(s)}\cosh(2K)^{3|F|},
\]
where $s^F$ reverses the spins in $F$. The right side as a function of $s$ belongs to the span of $\mathcal W$ for every $t$. Apply any dual coefficient functional in $t$ to see that the displayed function of $s$ belongs to this same span. For $j\in F$ it vanishes identically on $s_j=-\sigma_j$. Restricted independence forces it to vanish everywhere. Thus $Q$ is diagonal and the nonvanishing entries of $T$ force it to be scalar.

\subsection{Separating distant triangle pairs}
By translation fix $x_0=1$. Reversing all signs in the independence problem treats $x_0=-1$. Use triangular distance
\[
 d(v,w)=\max(|a|,|b|,|a+b|),\qquad (a,b)=v-w
\]
minimized over periodic representatives. In a putative dependence use square-free spin monomials, reducing $x_j^2=1$. Taking the coefficient at a marked spin means retaining all monomials containing it and removing that factor.

\sub{Two distant marks.} Let $v,w\ne0$ have distance at least three. Only pair products can contain both. One triangle must contain $v$, the other $w$, and the radius-one neighbourhoods are disjoint. At $v$ the six single-mark coefficient functions are
\[
 -\sigma u(1-\sigma u x_i)(1-\sigma u x_j),
 \qquad \{v,i,j\}=U .
\]
The three pairs $\{i,j\}$ partition the six neighbours. For an unpinned pair, comparing its quadratic and linear coefficients kills both amplitudes. At most one pair is pinned. There the remaining two affine functions are independent since $u\ne0$ and $1\pm u\ne0$. The tensor products for the two marks are therefore independent. Every pair containing such marks has zero coefficients.

For centres of distance at least three, at least one common translate of the two centres by $d\in D$ avoids the pin. For centres of distance two, one of $x,y,x+y$ differs by two on a local lift. Each of these coordinates ranges over two consecutive integers on a triangle. Choosing opposite extremes gives two vertices at distance at least three. A surviving pair must therefore contain the pin. Test the nine cross distances between vertices, omitting comparisons involving the pin. Only three pairs survive. These are the translates pinned at the unique far tip, with the other triangle opposite that tip. The next subsection gives the enumeration rule.

\sub{Adjacent centres.} For centres $i,j$ at distance one there is a unique axial pair of vertices at distance two in their union, one in each private part. For example for $i=0,j=e_1$ they are $0,2e_1$. Here axial means parallel to $e_1,e_2$ or $e_1-e_2$. No other adjacent pair spans those two vertices. Indeed the axial difference of length two decomposes uniquely into two unit steps of that direction, and the corresponding ordered difference in $D$ is unique.

Unless the pin is private or the mark pair occurs in one of the three surviving distance-two unions, take the coefficient at these two marks. Each triangle still has one unpinned private site. Hold the shared spin fixed. The four products on the two remaining private sites are independent by the two distinct slopes $\pm u$, with nonzero shared factors. This eliminates all but eighteen adjacent pairs.

\subsection{The finite polynomial calculation}
Use lexicographic order on coordinate pairs.

Start with centres in $[-5,5]^2$. Keep the three distance-two pairs $U,V$ for which every distance between $U\setminus\{0\}$ and $V\setminus\{0\}$ is at most two. Keep the adjacent pairs with the pin in $U\triangle V$ or with both axial marks in a common retained distance-two union. There are 21 pairs altogether. Their union $B_0$ has 25 sites and contains 15 complete triangles, including all those through the pin. The enumeration is local. A surviving distance-two pair must contain the pin, hence its centres are within distance three of it. Its vertices are within four. For the adjacent test a centre is within one of a marked vertex. Consequently the indicated window suffices, and $L\ge15$ prevents any additional identifications.

A remaining triangle not contained in $B_0$ is unpinned. Its cubic monomial and a pair containing an exterior vertex are unique among the remaining terms, which eliminates its two amplitudes. Change the two functions on each remaining triangle to
\[
 E_U=\sum_{\{i,j\}\subset U}x_ix_j,\qquad
 O_U=\sum_{i\in U}x_i+q\prod_{i\in U}x_i .
\]
Indeed $R_{U,\sigma}=1+q E_U-\sigma u O_U$. This is an invertible triangular change including the constant and lower terms of products.

Take columns in the order $1$, then $E,O$ per single triangle, then $EE,EO,OE,OO$ per retained pair, distance two first, with centre lists in lexicographic order within each group. Reduce products by symmetric difference and delete the pinned site. Retain as row labels the spin monomials with nonzero polynomial coefficient in at least one column, including the constant. Order them by decreasing cardinality, breaking ties lexicographically on their sorted lists. The resulting coefficient matrix $M(q)$ has size $265\times115$.

Use the pivot columns of $M(2)^{\mathsf T}$ in left-to-right order as row indices of $M(q)$, giving a square matrix $C(q)$. The sum of the column degree bounds is $15+4\cdot21=99$. With $X_a,Y_a$ bases in columns for the right and left null spaces of $C(a)$, exact rational elimination gives $\det C(2)=2^{30}$ and
\[
\begin{array}{c|cc}
 a&\dim\ker C(a)&\operatorname{rank}(Y_a^{\mathsf T} C'(a) X_a)\\ \hline
 0&25&20\\
 1&57&45
\end{array}.
\]
These small integer data suffice. If the nullity is $m$ and the displayed rank is $b$, put the constant matrix at $a$ into rank normal form by constant row and column operations. The last $m$ columns contain a factor $q-a$. After division the lower right block at $a$ has rank $b$ and the lower left block vanishes. Another $m-b$ factors therefore divide the determinant, by taking constant row combinations vanishing at $a$. Thus the orders are at least $30$ and $69$. The degree bound and the value at 2 now give
\begin{equation}
 \det C(q)=q^{30}(q-1)^{69}.
\end{equation}
This proves the required independence for $0<q<1$. The accompanying scripts reproduce the rank calculation and the direct polynomial determinant. For this body-diagonal transfer the case of three or more simultaneous flips remains open.

\end{document}